\documentclass{eptcs}
\providecommand{\event}{ACL2 Workshop 2026} 

\usepackage{iftex}
\ifpdf
  \usepackage[T1]{fontenc}        
\else
  \usepackage{breakurl}           
\fi

\newenvironment{twocol}
  {\par\medskip\noindent\minipage[t]{0.49\textwidth}}
  {\endminipage\par\medskip}
\newcommand{\colbreak}{\endminipage\hfill\minipage[t]{0.49\textwidth}}

\usepackage{amsmath}
\usepackage{amssymb}
\usepackage{amsthm}
\usepackage{aliascnt}
\usepackage{tikz}
\usetikzlibrary{positioning,arrows.meta,calc}
\usepackage[htt]{hyphenat}     
\usepackage{fancyvrb}
\RecustomVerbatimEnvironment{verbatim}{Verbatim}{fontsize=\scriptsize}
\fvset{baselinestretch=0.85}
\hypersetup{hidelinks,pdftitle={Formalizing the Connectivity Theorem for the Matrix Multiplication Flip Graph in ACL2},pdfauthor={Quan Luu, Zeke Medley, Panagiotis Manolios}}
\usepackage{cleveref}

\newtheorem{theorem}{Theorem}[section]
\newaliascnt{lemma}{theorem}
\newtheorem{lemma}[lemma]{Lemma}
\aliascntresetthe{lemma}
\crefname{lemma}{Lemma}{Lemmas}
\Crefname{lemma}{Lemma}{Lemmas}
\theoremstyle{definition}
\newaliascnt{definition}{theorem}
\newtheorem{definition}[definition]{Definition}
\aliascntresetthe{definition}
\crefname{definition}{Definition}{Definitions}
\Crefname{definition}{Definition}{Definitions}
\newaliascnt{example}{theorem}
\newtheorem{example}[example]{Example}
\aliascntresetthe{example}
\crefname{example}{Example}{Examples}
\Crefname{example}{Example}{Examples}
\theoremstyle{remark}
\newaliascnt{remark}{theorem}

\aliascntresetthe{remark}

\title{Formalizing the Connectivity Theorem for the Matrix Multiplication Flip Graph in ACL2\thanks{Parts of this paper were drafted with the assistance of Claude (Anthropic).}}
\author{Quan Luu
\institute{Northeastern University\\ Boston, MA, USA}
\email{luu.qu@northeastern.edu}
\and
Zeke Medley
\institute{Northeastern University\\ Boston, MA, USA}
\email{medley.g@northeastern.edu}
\and
Panagiotis Manolios
\institute{Northeastern University\\ Boston, MA, USA}
\email{p.manolios@northeastern.edu}
}
\def\titlerunning{Formalizing Flip Graph Connectivity in ACL2}
\def\authorrunning{Q. Luu, Z. Medley \& P. Manolios}

\begin{document}

\maketitle

\begin{abstract}
The vertices of the matrix multiplication flip graph are ways to compute the product of matrices; some ways require fewer scalar multiplications than others.  Several recent records for computing the matrix product with as few multiplications as possible have been found by searching the flip graph.  One important property for search is that the graph is connected: all unknown schemes are reachable from known ones.  We give a complete ACL2 formalization of a proof of flip graph connectivity over $\mathbb{F}_2$, and prove that the vertices of the graph are exactly the bilinear matrix multiplication algorithms up to a natural equivalence.  We also report our experience using a large language model as a proof-engineering assistant, including an experiment in which a model formalized the same theorem unassisted, and what makes such assistance effective for ACL2 developments.
\end{abstract}

\section{Introduction}\label{sec:intro}

A matrix multiplication scheme is a way to compute the product of two matrices, and its rank is the number of scalar multiplications it uses. Finding schemes of low rank for small fixed formats is a classical problem, and recent years have seen rapid progress over the field $\mathbb{F}_2$\footnote{$\mathbb{F}_2$ is the field with two elements, also written GF(2): its elements are 0 and 1, addition is exclusive or, and multiplication is and.}: rank 47 for $4\times 4$ matrices~\cite{fawzi2022discovering}, rank 93 for $5\times 5$ and rank 153 for $6\times 6$~\cite{moosbauer2025flipgraphs}, and rank 245 for $7\times 7$~\cite{medley2027gpu}.  Most of these results were found by algorithms that search the matrix multiplication flip graph, introduced by Kauers and Moosbauer~\cite{kauers2023flip}.  Its vertices are schemes, and its edges are local transformations that change a scheme without changing what it computes; search moves along edges from a known scheme, looking for one of lower rank.

Which schemes such a search can reach is, therefore, a basic question about the graph. Kauers and Moosbauer's flip graph has flip and reduction edges, and it is shown to be weakly connected~\cite{kauers2023flip}. Arai et al.~\cite{arai2024adaptive} added a third kind of edge, the plus transformation, and proved that the resulting directed graph is strongly connected over $\mathbb{F}_2$. Their proof still relies on reduction edges, which are computationally expensive and often omitted in practical searches. Medley et al.~\cite{medley2027gpu} showed that over $\mathbb{F}_2$ flip and plus edges
alone suffice for strong connectivity, removing the need for reduction edges.

In this paper, we formalize the connectivity proof of Medley et al.~\cite{medley2027gpu} in ACL2~\cite{kaufmann2000car,acl2books}. Apart from having a correctness guarantee from a machine-checked proof, another motivation for formalizing the result comes from the proof of Arai et al.~\cite{arai2024adaptive}. We are not disputing the statement of the theorem, but the main transformation procedure of the proof depends on an invariant that is neither established nor maintained; the gap and a counterexample to the procedure are discussed in Medley et al.~\cite{medley2027gpu}. Thus, having a formal proof ensures that every step of the proof is covered and no gaps remain.

Our contributions are the following.
\begin{itemize}
\item A complete ACL2 formalization of the connectivity theorem of Medley et al~\cite{medley2027gpu}.  Schemes over $\mathbb{F}_2$ are represented as multisets of matrix triples, and the flip and plus transformations as operations on them. The main theorem states that there exists a path from any scheme to any other scheme. The development is 29 books and 791 theorems, and is in the supporting materials for this paper.
\item A discussion of how a large language model was used in the development of the proof in ACL2, mainly how the authors interacted with the model and how well it performed proof tasks using ACL2, and an experiment in which a model, given only the companion paper, formalized it without human intervention after the initial prompt; we compare the two developments and use ACL2s random testing to test that their main theorems agree.
\end{itemize}

The paper is structured as follows. \Cref{sec:prelims} fixes notation and defines the flip graph. \Cref{sec:bits} describes the representation of $\mathbb{F}_2$ matrices, and \Cref{sec:flipgraph} the representation of the flip graph itself, ending with the statement of the main theorem. \Cref{sec:algos} relates schemes to algorithms. \Cref{sec:outline} sketches the informal proof. The three technical sections that follow mirror it: \Cref{sec:span} on spanning, \Cref{sec:adding} on adding summands, and \Cref{sect:deleting} on removing them; \Cref{sect:assembly} assembles the connectivity theorem. \Cref{sec:ai} discusses the use of AI assistance, and \Cref{sec:concl} concludes the paper.

\section{Preliminaries}\label{sec:prelims}
Throughout, $\uplus$ is multiset union, $\cup$ set union, and $\setminus$ both multiset and set difference. Our definitions are over $\mathbb{F}_2$, consistent with the proof. The definitions extend to any field, but the connectivity proof does not: it deletes identical pairs of summands, which relies on $1+1=0$. We also only consider square matrices, but our definitions can be extended to rectangular ones.

\subsection{Matrix Multiplication Tensors}

\begin{definition}[Rank-one tensor]
Rank-one tensors are non-zero tensors that can be written as $A\otimes B\otimes C$ for some matrices $A,B,C\in \mathbb{F}_2^{n\times n}$.
\end{definition}

The matrix multiplication tensor is defined as follows.

\begin{definition}[Matrix Multiplication Tensor~\cite{medley2027gpu}]\label{def:mmt}
For $n\in\mathbb{N}$, we define the matrix multiplication tensor $\mathcal{M}^{(n)}\in\mathbb{F}_2^{n\times n}\otimes\mathbb{F}_2^{n\times n}\otimes\mathbb{F}_2^{n\times n}$ such that for all $n\times n$ matrices $D,F\in \mathbb{F}_2^{n\times n}$ and all $k,\ell$,
\begin{equation} \label{eq:matmul-tensor-def} (DF)_{k,\ell} = \sum_{g,h,i,j=1}^{n} \mathcal{M}^{(n)}_{g,h,i,j,k,\ell} D_{g,h} F_{i,j}. \end{equation}
Equivalently, $\mathcal{M}^{(n)}$ records which products of entries of $D$ and $F$ contribute to each entry of $DF$.
\end{definition}

The intuition behind the dimension of $\mathcal{M}^{(n)}$ comes from its decompositions. A rank-$R$ decomposition of $\mathcal{M}^{(n)}$ writes it as a sum of $R$ rank-one tensors,
\begin{equation} \label{eq:rank-r-decomposition} \mathcal{M}^{(n)} = \sum_{r=1}^{R} A^{(r)} \otimes B^{(r)} \otimes C^{(r)}.
\end{equation}

Substituting into~\eqref{eq:matmul-tensor-def} and collecting terms, we have:
\[ (DF)_{k,\ell} = \sum_{r=1}^{R} C^{(r)}_{k,\ell}\, m_r,\text{ where } m_r = \left( \sum_{g,h} A^{(r)}_{g,h}D_{g,h} \right) \left( \sum_{i,j} B^{(r)}_{i,j}F_{i,j} \right).
\]
The entries of $D$ and $F$ meet only inside the $R$ products $m_r$, each of a linear form in $D$ by a linear form in $F$; every other operation is an addition.  A decomposition with $R$ terms is thus a way to multiply matrices with $R$ scalar multiplications.  Conversely, any bilinear algorithm with $R$ multiplications is a rank-$R$ decomposition~\cite{kauers2023flip}. For further assurance of these claims, we formalize both directions in ACL2 in \Cref{sec:algos}.

\subsection{The Matrix Multiplication Flip Graph}
\begin{definition}[Schemes and vertices~\cite{medley2027gpu}] \label{def:vertices} The vertices of the matrix multiplication flip graph for $n \times n$ matrix multiplication are multisets \[ S = \left\{ A^{(1)} \otimes B^{(1)} \otimes C^{(1)}, \ldots, A^{(|S|)} \otimes B^{(|S|)} \otimes C^{(|S|)} \right\} \] of nonzero rank-one tensors satisfying \[ \sum_{s \in S} s = \mathcal{M}^{(n)}. \] We call such a multiset a scheme. The size $|S|$ is the rank of the scheme. \end{definition}

To better illustrate what a scheme looks like, here is the well-known Strassen's rank-7 scheme for multiplying two $2\times 2$ matrices. We define a \emph{unit matrix} $E_{i,j}\in\mathbb{F}_2^{n\times n}$ as an $n\times n$ matrix with a 1 at position $(i,j)$ and a 0 everywhere else.

\begin{example}[Strassen's algorithm] \label{ex:strassen}
For ease of notation, we use $a_{i,j}$, $b_{i,j}$, $c_{i,j}$ to represent unit matrices $E_{i,j}$ in the first, second and third position. For $n = 2$, Strassen's algorithm~\cite{strassen1969matmul2x2} is the following scheme of rank $7$, written over $\mathbb{F}_2$:
\begin{align*}
\mathcal{M}^{(2)} &= (a_{1,1}+a_{2,2}) \otimes (b_{1,1}+b_{2,2}) \otimes (c_{1,1}+c_{2,2})
 + (a_{2,1}+a_{2,2}) \otimes b_{1,1} \otimes (c_{2,1}+c_{2,2}) \\
&+ a_{1,1} \otimes (b_{1,2}+b_{2,2}) \otimes (c_{1,2}+c_{2,2})
 + a_{2,2} \otimes (b_{1,1}+b_{2,1}) \otimes (c_{1,1}+c_{2,1}) \\
&+ (a_{1,1}+a_{1,2}) \otimes b_{2,2} \otimes (c_{1,1}+c_{1,2})
 + (a_{1,1}+a_{2,1}) \otimes (b_{1,1}+b_{1,2}) \otimes c_{2,2} \\
&+ (a_{1,2}+a_{2,2}) \otimes (b_{2,1}+b_{2,2}) \otimes c_{1,1}.
\end{align*}
The first summand, for instance, says that $(D_{1,1}+D_{2,2})(F_{1,1}+F_{2,2})$ is computed once and added into entries $(1,1)$ and $(2,2)$ of the product.
\end{example}

Finally, we define the edges of the flip graph. There are two kinds of edges, a \emph{flip} and a \emph{plus}.

\begin{definition}[Flip and plus transformations~\cite{medley2027gpu}] \label{def:edges} Let $S$ be a scheme. If $S$ can be transformed into $S'$ by one of the following operations, then there is a directed edge from $S$ to $S'$.

\textbf{Flip.} Flip on the $A$ position applies to two summands \( A \otimes B \otimes C\), \( A' \otimes B' \otimes C' \) with $A=A'$ and replaces them by \(A \otimes B \otimes (C+C')\), \(A' \otimes (B'-B) \otimes C'. \)
Equivalently, \[ \begin{aligned} S' = S &\setminus \left\{ A \otimes B \otimes C, A' \otimes B' \otimes C' \right\} \\ &\uplus \left\{ A \otimes B \otimes (C+C'), A' \otimes (B'-B) \otimes C' \right\}, \end{aligned} \] with any zero summands deleted.

\textbf{Plus.} Plus on the $A$ position takes two summands \(A \otimes B \otimes C\), \(A' \otimes B' \otimes C', \) and replaces the second summand by two summands: \((A'-A) \otimes B' \otimes C'\), and \(A \otimes B' \otimes C'. \)
Equivalently,
\[ \begin{aligned} S' = S &\setminus \left\{ A' \otimes B' \otimes C' \right\} \\ &\uplus \left\{ (A'-A) \otimes B' \otimes C', A \otimes B' \otimes C' \right\}, \end{aligned} \] with any zero summands deleted.

These transformations on the $B$ and $C$ positions are defined analogously.
\end{definition}

Both transformations preserve the sum of the rank-one tensors in a scheme: in each case the inserted summands sum to the summands they replace. Therefore, every vertex reached by such a transformation is again a decomposition of $\mathcal{M}^{(n)}$.

\subsection{ACL2 Development}
We formalize the connectivity proof using the ACL2 theorem prover. Throughout the development we use \texttt{define} and \texttt{defrule} from the \texttt{std} library in place of the built-in \texttt{defun} and \texttt{defthm}; this is a matter of convenience only, and is the convention in every listing that follows. Listings show the actual events with proof hints hidden, for ease of reading. The development is in the supporting materials for this paper, where \texttt{overview-prelims.lisp} and \texttt{overview-proof.lisp} restate, with commentary, every definition and theorem mentioned here, and \texttt{overview-algo.lisp} does the same for \Cref{sec:algos}.

\section{Bit Lists and Bit Matrices}
\label{sec:bits}

Over $\mathbb{F}_2$ a matrix entry is a bit, addition is \texttt{bitxor}, and every element is its own negation. A vector is a true list of bits, and a matrix is a list of its rows. Each has two recognizers, one structural and one that fixes the dimensions.

\begin{twocol}
\begin{verbatim}
(define bit-list-p (x)
  :enabled t
  :returns (yes/no booleanp)
  (if (atom x)
      (null x)
    (and (bitp (car x))
         (bit-list-p (cdr x)))))

\end{verbatim}
\colbreak
\begin{verbatim}
(define bit-listnp (x (n natp))
  :returns (yes/no booleanp)
  (if (zp n)
      (null x)
    (and (consp x)
         (bitp (car x))
         (bit-listnp (cdr x) (1- n)))))
\end{verbatim}
\end{twocol}

\texttt{bit-list-listp} and \texttt{(bit-matp a m n)} do the same for matrices. The structural recognizers are the guards; \texttt{bit-list-add} below calls \texttt{bitxor}, whose guard requires integers, and \texttt{bit-list-p} on the arguments supplies that. The dimensioned recognizers are what the theorems are stated with, since the facts the proofs use are about objects of the same size. Both are needed because most operations take no dimension argument, so their guards and \texttt{:returns} cannot mention an $n$. Every operation therefore has the same shape: the guard and the \texttt{:returns} use the structural recognizers, and a separate theorem states that inputs of the right size give an output of the right size.

\begin{verbatim}
(define bit-list-add ((x bit-list-p) (y bit-list-p))
  :returns (z bit-list-p)
  (if (and (consp x) (consp y))
      (cons (bitxor (car x) (car y))
            (bit-list-add (cdr x) (cdr y)))
    nil))

(defrule bit-listnp-of-bit-list-add
  (implies (and (bit-listnp x n)
                (bit-listnp y n))
           (bit-listnp (bit-list-add x y) n)))
\end{verbatim}

\texttt{bit-list-add} truncates to the shorter argument, so its commutativity and associativity hold without hypotheses. \texttt{bit-mat-add} applies it row by row, \texttt{(bit-listn0 n)} and \texttt{(bit-mat0 m n)} are the zero vector and the zero matrix, and \texttt{bit-list-scale} multiplies a list by a bit. The tensor of a scheme in \Cref{sec:flipgraph} is built from two further operations: \texttt{bit-list-outer}, the outer product of two bit lists, and \texttt{mat-flat}, the row-major flattening of a matrix. One algebraic fact about addition does the cancelling everywhere in the connectivity argument.

\begin{verbatim}
(defrule bit-list-add-same
  (implies (bit-listnp x n)
           (equal (bit-list-add x x)
                  (bit-listn0 n))))
\end{verbatim}

Its consequence, that two lists of the same length sum to zero if and only if they are equal, is what decides whether a summand vanishes.

\section{The Flip Graph in ACL2}
\label{sec:flipgraph}

\subsection{Summands and Schemes}

A summand is a triple $(A,B,C)$ of non-zero matrices, representing the rank-one tensor $A \otimes B \otimes C$, and a scheme is a multiset of summands, as in \Cref{def:vertices}. \texttt{(summand a b c)} builds the triple, and \texttt{mat-triplep} is its structural recognizer. The predicate \texttt{summandp} recognizes a summand of an $n$-scheme: three $n \times n$ factors, none of which is zero.

\begin{twocol}
\begin{verbatim}
(define summandp (s (n natp))
  :enabled t
  :returns (yes/no booleanp)
  (and (mat-triplep s)
       (bit-matp (car s) n n)
       (bit-matp (cadr s) n n)
       (bit-matp (caddr s) n n)
       (not (summand0p s n))))
\end{verbatim}
\colbreak
\begin{verbatim}
(define schemep (x (n natp))
  :enabled t
  :returns (yes/no booleanp)
  (and (obag::bagp x)
       (summand-listp x n)))
\end{verbatim}
\end{twocol}

We represent a scheme as an ordered bag from \texttt{std/obags}, the standard ACL2 library for finite multisets. An ordered bag is a list sorted by ACL2's total order \texttt{<<} in which elements may repeat. An advantage of this is that we can use standard equality for proving equivalence between ordered bags, and not have to care about permutations or occurrence counts. \Cref{def:vertices} also requires the summands to sum to $\mathcal{M}^{(n)}$. We defer that condition to \texttt{correct-schemep} in \Cref{sec:tensor}; \texttt{schemep} recognizes the multiset structure alone.

\subsection{Flip and Plus}
\label{sec:zerodrop}

We write $s[p]$ for the factor of a summand $s$ at position $p \in \{0,1,2\}$, where $0$, $1$, $2$ stand for $A$, $B$, $C$, and $s[p\rightarrow M]$ for $s$ with that factor replaced by $M$. These are the functions \texttt{summand-get-pos} and \texttt{summand-set-pos}. The functions \texttt{pos-next} and \texttt{pos-prev} step through the three positions cyclically.

\begin{verbatim}
(define flip ((s1 mat-triplep) (s2 mat-triplep) (p natp))
  :enabled t
  :returns (l mat-triple-listp :hyp :guard)
  (let ((q (pos-next p))
        (r (pos-prev p)))
    (list (summand-set-pos s1 r (bit-mat-add (summand-get-pos s1 r)
                                             (summand-get-pos s2 r)))
          (summand-set-pos s2 q (bit-mat-add (summand-get-pos s2 q)
                                             (summand-get-pos s1 q))))))

(define plus ((target mat-triplep) (pivot mat-triplep) (p natp))
  :enabled t
  :returns (l mat-triple-listp :hyp :guard)
  (list (summand-set-pos target p (bit-mat-add (summand-get-pos target p)
                                               (summand-get-pos pivot p)))
        (summand-set-pos target p (summand-get-pos pivot p))))
\end{verbatim}

These are the two transformations of \Cref{def:edges}, with subtraction read as addition. The other positions are obtained by cyclic rotation.

\Cref{def:edges} ends both cases with the words ``any zero summands deleted''. In our development every insertion into a scheme goes through \texttt{insert-all-nonzero}, which drops any summand that has a zero factor.

\begin{verbatim}
(define insert-all-nonzero ((l mat-triple-listp) (s obag::bagp) (n natp))
  :enabled t
  :returns (s1 obag::bagp :hyp (obag::bagp s))
  (if (atom l)
      s
    (if (summand0p (car l) n)
        (insert-all-nonzero (cdr l) s n)
      (obag::insert (car l) (insert-all-nonzero (cdr l) s n)))))
\end{verbatim}

Zero summands are thus excluded twice. As a consequence, when an output of a move would be zero it is dropped, and the identity we prove still holds; in particular, \texttt{add-duplicate} in \Cref{sec:adding} needs no hypothesis to rule out a zero summand.

\subsection{Moves and Paths}

A move is a list \texttt{(:flip p s1 s2)} or \texttt{(:plus p s1 s2)}, giving the kind of transformation, the position, and the two summands involved. \texttt{move-validp} holds on a scheme if the two summands are present in it and, for a flip, agree at position $p$. When the two summands are the same, presence means multiplicity at least two, since a bag does not distinguish occurrences of an element and membership alone would allow a move to consume the same summand twice. \texttt{apply-move} deletes the summands a move consumes, namely the target of a plus or both summands of a flip, and inserts the outputs with \texttt{insert-all-nonzero}. A path is a list of moves; \texttt{apply-moves} applies them in order, and \texttt{path-validp} holds if each move is valid on the scheme produced by the moves before it. A valid path takes an $n$-scheme to an $n$-scheme.

\begin{verbatim}
(defrule schemep-of-apply-moves
  (implies (and (schemep sch n)
                (path-validp moves sch n))
           (schemep (apply-moves moves sch n) n)))
\end{verbatim}

\subsection{What a Scheme Computes}
\label{sec:tensor}

We represent a tensor over $n \times n$ matrices as a flat bit list of length $n^6$. The tensor of a summand is the outer product of the row-major flattenings of its three factors, and \texttt{(scheme-sum l n)} adds the tensors of the summands of a list. Using flat lists allows us to reuse bit operations, like \texttt{bit-list-add} and \texttt{bit-listn0}, for tensors.

\begin{Verbatim}[fontsize=\scriptsize,samepage=true]
(define tensor ((a bit-list-listp) (b bit-list-listp) (c bit-list-listp))
  :returns (tt bit-list-p :hyp :guard)
  (bit-list-outer (mat-flat a)
                  (bit-list-outer (mat-flat b) (mat-flat c))))
\end{Verbatim}

The matrix multiplication tensor is the sum in~\Cref{lemma:mmt}, with indices from $0$ and $E_{ij}$ built by \texttt{(bit-mat-unit i j m n)}. We define it with three nested recursions, one for each of the three indices. \texttt{mm-tensor-3} sums over $k$ for fixed $i$ and $j$; \texttt{mm-tensor-2} sums the result over $j$ for fixed $i$; \texttt{mm-tensor-1} sums that over $i$; and \texttt{mm-tensor} starts all three indices at $n$.

\begin{verbatim}
(define mm-tensor-3 ((i natp) (j natp) (k natp) (n natp))
  :returns (tt bit-list-p)
  :verify-guards :after-returns
  (if (zp k)
      (bit-listn0 (* n n n n n n))
    (bit-list-add
     (tensor (bit-mat-unit i j n n)
             (bit-mat-unit j (1- k) n n)
             (bit-mat-unit i (1- k) n n))
     (mm-tensor-3 i j (1- k) n))))

(define mm-tensor ((n natp))
  :returns (tt bit-list-p)
  (mm-tensor-1 n n))
\end{verbatim}

That this sum is the tensor of \Cref{def:mmt} is proved in \Cref{sec:span}. A scheme is correct if it is well formed and its tensor is \texttt{mm-tensor}. This is the notion of scheme in \Cref{def:vertices}.

\begin{Verbatim}[fontsize=\scriptsize,samepage=true]
(define correct-schemep (sch (n natp))
  :returns (yes/no booleanp)
  (and (schemep sch n)
       (equal (scheme-sum sch n) (mm-tensor n))))
\end{Verbatim}

A valid path preserves the tensor of a scheme and therefore preserves correctness. The proof uses the fact that over $\mathbb{F}_2$ deleting a summand changes the tensor of a scheme in the same way as inserting it, so that the effect of a single move follows from the linearity of \texttt{tensor} in each factor. The case of a path follows by induction.

\begin{verbatim}
(defrule correct-schemep-of-apply-moves
  (implies (and (correct-schemep sch n)
                (path-validp moves sch n)
                (natp n))
           (correct-schemep (apply-moves moves sch n) n)))
\end{verbatim}

\subsection{The Main Theorem}

For any two correct schemes of the same size $n \geq 2$, the path \texttt{main-path}, defined in \Cref{sect:assembly}, is valid from the first, and applying it yields the second.

\begin{Verbatim}[fontsize=\scriptsize,samepage=true]
(defrule flip-plus-connectivity
  (implies (and (correct-schemep sch n)
                (correct-schemep sch2 n)
                (natp n) (<= 2 n))
           (b* ((path (main-path sch sch2 n))
                (res (apply-moves path sch n)))
             (and (path-validp path sch n)
                  (equal res sch2)))))
\end{Verbatim}

The theorem contains no existential quantifier: the path is a function of the two schemes, and the theorem states what applying it produces. The formal versions of the four lemmas of the informal proof have the same form.

\subsection{Schemes and Algorithms}
\label{sec:algos}

We provide additional proofs to make concrete the relationship between a matrix multiplication algorithm and a scheme. We created a simple expression language for describing bilinear matrix multiplication algorithms; interested readers can find its detailed description in \texttt{matmul-expr.lisp} in the supporting materials. Here is a summary of things we proved.

An algorithm is correct when it returns the product on all inputs.

\begin{Verbatim}[fontsize=\scriptsize,samepage=true]
(defun-sk algo-correctp (alg n)
  (forall (d f)
          (implies (and (bit-matp d n n)
                        (bit-matp f n n))
                   (equal (eval-algo alg d f n)
                          (bit-mat-mul d f n)))))
\end{Verbatim}

\textbf{Existence.} We prove that the main theorem is never vacuously true by showing that
converting the textbook algorithm for matrix multiplication produces a correct scheme for
every $n$.

\begin{Verbatim}[fontsize=\scriptsize,samepage=true]
(defrule correct-schemep-of-naive-algo-scheme
  (implies (natp n)
           (correct-schemep (algo-scheme (naive-algo n) n) n)))
\end{Verbatim}

\textbf{Soundness.} We prove that any correct scheme can be converted into a correct matrix
multiplication algorithm.

\begin{Verbatim}[fontsize=\scriptsize,samepage=true]
(defrule scheme-algo-correct
  (implies (and (correct-schemep sch n) (natp n) (< 0 n))
           (algo-correctp (scheme-algo sch n) n)))
\end{Verbatim}

\textbf{Completeness.} We prove that any correct bilinear algorithm for multiplying matrices
translates to a correct scheme.

\begin{Verbatim}[fontsize=\scriptsize,samepage=true]
(defrule algo-to-correct-scheme
  (implies (and (algop alg n) (natp n) (< 0 n) (algo-correctp alg n))
           (correct-schemep (algo-scheme alg n) n)))
\end{Verbatim}

\textbf{Equivalence.} We prove that schemes represent an equivalence class for matrix multiplication algorithms. Two algorithms are \texttt{scheme-equiv} when they translate to the same scheme, an equivalence relation registered with \texttt{defequiv}. Converting a scheme and translating back is the identity, so the classes are in bijection with schemes, and equivalent algorithms compute the same function. The vertices of the flip graph are thus the bilinear algorithms up to this equivalence, and \texttt{flip-plus-connectivity} could be interpreted as saying that any correct bilinear algorithm can be turned into any other by flips and pluses on its scheme.

\section{The Proof, Informally}
\label{sec:outline}

The theorem and the lemmas it rests on are stated below as they appear in Medley et al.~\cite{medley2027gpu}, so that they can be compared with the formal statements in the following sections.

\begin{theorem}[Flip-plus connectivity~\cite{medley2027gpu}] \label{thm:main}
Over $\mathbb{F}_2$, for every $n \ge 2$, the directed matrix multiplication flip graph whose edges are ordinary flip and plus transformations is strongly connected. Equivalently, for any two schemes $S$ and $S'$ for $\mathcal{M}^{(n)}$, there is a directed path from $S$ to $S'$ using only flip and plus transformations.
\end{theorem}

\begin{lemma}[Matrix multiplication tensor~\cite{medley2027gpu}]\label{lemma:mmt}
    The matrix multiplication tensor for multiplying two $n \times n$ matrices is
    \[
    \mathcal{M}^{(n)}=\sum_{i=1}^n \sum_{j=1}^n \sum_{k=1}^n E_{ij} \otimes E_{jk} \otimes E_{ik},
    \]
    where $E_{ij}$ is an $n \times n$ matrix with a $1$ at position $(i,j)$ and zeros everywhere else.
\end{lemma}

\begin{lemma}[Spanning~\cite{medley2027gpu}]
\label{lemma:span}
Let $S$ be a scheme for $\mathcal{M}^{(n)}$. Then the $A$-components of the summands of $S$ span the full space of $n \times n$ matrices, and likewise for the $B$- and $C$-components.
\end{lemma}

\begin{lemma}[Adding a duplicate sum~\cite{medley2027gpu}]
\label{lemma:add-duplicate-sum}
Let $S$ be a scheme over $\mathbb{F}_2$, and suppose $A\otimes B\otimes C$ and $A'\otimes B'\otimes C'$ are summands of $S$. Let $X=A+A'$. Then there is a path from $S$ to $S \uplus \left\{ X\otimes B\otimes C,\; X\otimes B\otimes C \right\}$. Analogous statements hold for the $B$ and $C$ positions.
\end{lemma}
As in \Cref{def:edges}, zero summands are omitted from the target: when $A=A'$, $X=0$ and the path is empty.

\begin{lemma}[Adding an arbitrary summand~\cite{medley2027gpu}]
\label{lem:add-arbitrary}
Let $S$ be a scheme over $\mathbb{F}_2$ with $n \ge 2$, and let $X, Y, Z$ be nonzero $n \times n$ matrices. Then there is a path from $S$ to $S \uplus \{X \otimes Y \otimes Z,\; X \otimes Y \otimes Z\}$.
\end{lemma}

\begin{lemma}[Removing a zero-summing submultiset~\cite{medley2027gpu}]
\label{lemma:zero-subset}
Let $S$ be a scheme over $\mathbb{F}_2$ with $n \ge 2$ and let $R \subseteq S$ be a submultiset whose summands sum to zero. Then there is a path from $S$ to $S \setminus R$.
\end{lemma}

The proof depends on one property of $\mathbb{F}_2$: two identical summands cancel, so a flip removes them. \Cref{lemma:add-duplicate-sum} is the only lemma that adds summands. Since the $A$-component of the summand it adds is the sum of two $A$-components already in the scheme, iterating it reaches any matrix in their span, which by \Cref{lemma:span} is the whole space; repeating this in the $B$ and $C$ positions gives \Cref{lem:add-arbitrary}. \Cref{lemma:zero-subset} first rewrites each summand of $R$, one factor at a time, as a sum of summands whose factors are unit matrices; this leaves the sum of $R$ unchanged, so it is still zero. The tensors $E_{ab} \otimes E_{cd} \otimes E_{ef}$ form the standard basis and are linearly independent, so a sum of them is zero over $\mathbb{F}_2$ only if each occurs an even number of times. The decomposed $R$ therefore consists of identical pairs, and a flip of a summand with itself deletes each pair. For \Cref{thm:main}, \Cref{lem:add-arbitrary} applied to each summand of $S'$ takes $S$ to $S \uplus S' \uplus S'$. Since $S$ and $S'$ both sum to $\mathcal{M}^{(n)}$, the submultiset $S \uplus S'$ sums to $\mathcal{M}^{(n)}+\mathcal{M}^{(n)}=0$. \Cref{lemma:zero-subset} removes it, and the second copy of $S'$ remains.

\section{Spanning}
\label{sec:span}

\Cref{lemma:span} states that the $A$-components of the summands of any scheme for $\mathcal{M}^{(n)}$ span the space of $n \times n$ matrices, and likewise for the $B$- and $C$-components. \Cref{lemma:add-duplicate-sum} adds a summand whose $A$-component is the sum of two $A$-components already in the scheme, so by iterating it one can reach any $A$-component in the span of those present, and the spanning lemma says that this span is the whole space. We do not prove that a suitable linear combination exists; we define a function that returns a list of summands of the scheme whose $A$-components sum to a given target, and prove that it does so and that the list has the properties the construction in \Cref{sec:adding} needs.

\subsection{The Span Lemma}

We formalize~\Cref{lemma:mmt} as an entry law, \texttt{nth-of-mm-tensor}: the entry of \texttt{(mm-tensor n)} at the index of $((i_a,j_a),\allowbreak(i_b,j_b),\allowbreak(i_c,j_c))$ is $1$ if $j_a = i_b$, $i_a = i_c$ and $j_b = j_c$, and $0$ otherwise. Every fact about matrix multiplication used in the development is derived from this theorem. We proved it by induction over the three levels of \texttt{mm-tensor}, using lemmas that give the \texttt{nth} entry of each operation of \Cref{sec:bits}.

We state the spanning lemma with the linear combination made explicit. For fixed $i$ and $j$ and any $k$, the function \texttt{a-witness-sum} adds the $A$-factors of those summands whose coefficient $B[j,k] \cdot C[i,k]$ is $1$. On a correct scheme the result is the unit matrix $E_{ij}$.

\begin{Verbatim}[fontsize=\scriptsize,samepage=true]
(defrule span-lemma
  (implies (and (correct-schemep sch n)
                (natp n) (< 0 n)
                (natp i) (natp j) (natp k)
                (< i n) (< j n) (< k n))
           (equal (a-witness-sum sch i j k n)
                  (bit-mat-unit i j n n))))
\end{Verbatim}

The proof compares entries: entry $(a,b)$ of the witness sum is the entry of the tensor of the scheme at the index of $((a,b),(j,k),(i,k))$, which by correctness and the entry law is $1$ exactly when $a = i$ and $b = j$. \texttt{b-span-lemma} and \texttt{c-span-lemma} treat the other two components in the same way.

The rest of the section is built on one predicate, which decides whether a matrix is the sum of some sublist of a list of matrices. Over $\mathbb{F}_2$ the only coefficients are $0$ and $1$, so this can be decided by considering, for each element of the list, whether to skip it or to use it and subtract it from the target.

\begin{Verbatim}[fontsize=\scriptsize,samepage=true]
(define in-spanp ((x bit-list-listp) (mats bit-mat-list-p) (m natp) (n natp))
  :returns (yes/no booleanp)
  (if (atom mats)
      (equal x (bit-mat0 m n))
    (or (in-spanp x (cdr mats) m n)
        (in-spanp (bit-mat-add x (car mats)) (cdr mats) m n))))
\end{Verbatim}

\texttt{in-spanp} takes time exponential in the length of its list; our interest is in proving the theorem, not in running the construction. Its two branches are exactly the choices the witness below must record, so its correctness proof follows the same induction. In terms of \texttt{in-spanp}, the spanning lemma states that every matrix is in the span of the $A$-components of a correct scheme (\texttt{a-components-span-everything}), since the unit matrices span the whole space.

\subsection{The Chain}
\label{sec:chain}

\Cref{lem:add-arbitrary} requires more than the spanning lemma provides. For an arbitrary nonzero $X$ it needs a list of summands $u_1, \ldots, u_k$ of the scheme whose $A$-components, added to the $A$-component $A_0$ of a chosen seed summand, sum to $X$, and it needs each partial sum $A_0$, $A_0 + A(u_1)$, $A_0 + A(u_1) + A(u_2), \ldots$ to be nonzero, since a zero component would make the carried summand vanish on insertion.

The seed is the first summand of the scheme whose $A$-component differs from $X$. Such a summand exists when $n \geq 2$, since if every $A$-component were equal to $X$ they would span only $\{0, X\}$, contradicting \texttt{a-components-span-everything}. Its $A$-component $A_0$ is the starting point of the chain, and its $B$- and $C$-components are carried unchanged through \Cref{sec:adding}. The pool is built by \texttt{basis-new}, which traverses the summands of the scheme, starting with the seed already accumulated, and keeps a summand only if its $A$-component is not in the span of the $A$-components already kept; the seed is appended at the end. Two theorems establish that the pool is a basis. \texttt{arb-basis-spans} states that nothing is lost by discarding, so the pool spans the whole space, and \texttt{independentp-of-basis-new} states that no element of the pool is in the span of the elements after it.

The chain starts at $A_0$ and must end at $X$. Since $A_0 + (X + A_0) = X$ over $\mathbb{F}_2$, the $A$-components of the chain must sum to $X + A_0$, and that is the target passed to \texttt{span-witness}.

\begin{verbatim}
(define arb-coeffs ((sch mat-triple-listp) (x bit-list-listp) (n natp))
  :returns (coeffs bit-list-p)
  (span-witness (bit-mat-add x (car (find-summand-a-neq sch x)))
                (a-components (arb-basis sch x n))
                n n))

(define select-summands ((coeffs bit-list-p) (l mat-triple-listp))
  :measure (acl2-count l)
  :returns (us mat-triple-listp :hyp (mat-triple-listp l))
  (if (atom l)
      nil
    (if (equal (car coeffs) 1)
        (cons (car l) (select-summands (cdr coeffs) (cdr l)))
      (select-summands (cdr coeffs) (cdr l)))))

(define arb-us ((sch mat-triple-listp) (x bit-list-listp) (n natp))
  :returns (us mat-triple-listp :hyp :guard)
  (select-summands (arb-coeffs sch x n) (arb-basis sch x n)))
\end{verbatim}

The $A$-components of the selected summands sum to $X + A_0$.

\begin{Verbatim}[fontsize=\scriptsize,samepage=true]
(defruled lincomb-of-arb-coeffs
  (implies (and (correct-schemep sch n)
                (natp n) (<= 2 n)
                (bit-matp x n n))
           (equal (lincomb (arb-coeffs sch x n)
                           (a-components (arb-basis sch x n)) n n)
                  (bit-mat-add x (car (find-summand-a-neq sch x))))))
\end{Verbatim}

Independence is what guarantees that the partial sums are nonzero.

\begin{verbatim}
(define select-chain-okp ((p bit-list-listp) (coeffs bit-list-p)
                          (l mat-triple-listp) (n natp))
  :measure (acl2-count l)
  :returns (yes/no booleanp)
  (if (atom l)
      (not (equal p (bit-mat0 n n)))
    (if (equal (car coeffs) 1)
        (and (not (equal p (bit-mat0 n n)))
             (select-chain-okp (bit-mat-add p (car (car l)))
                               (cdr coeffs) (cdr l) n))
      (select-chain-okp p (cdr coeffs) (cdr l) n))))

(defruled select-chain-okp-when-independent
  (implies (and (independentp (cons p (a-components l)) n n)
                (bit-matp p n n)
                (summand-dim-listp l n)
                (natp n))
           (select-chain-okp p c l n)))
\end{verbatim}

This is the reason the seed is placed last in the pool. The combination that reaches $X + A_0$ may or may not use the $A$-component of the seed itself. If it does, then because the seed is last it is used at the final step, where the running total is $X$, which is nonzero by hypothesis. Every earlier total contains $A_0$ and is a nontrivial combination of independent matrices, hence nonzero. Medley et al.~\cite{medley2027gpu} split into two cases on the coefficient of $A_0$ in the expansion of $X$. If it is $1$, the chain is $X = A_0 + U_1 + \dots + U_t$. If it is $0$, the chain is $X = A_0 + U_1 + \dots + U_m + A_0$, which uses $A_0$ again as the last step. Placing the seed last in the pool produces the second ordering automatically, so the construction and its proofs need no case split.

\section{Adding Summands}
\label{sec:adding}

\subsection{Adding a Duplicate Sum}

The informal proof of \Cref{lemma:add-duplicate-sum} exhibits a sequence of moves. We define a function that returns that sequence and prove the lemma by executing it symbolically.

\begin{verbatim}
(define add-duplicate-path ((a1 bit-list-listp) (b1 bit-list-listp) (c1 bit-list-listp)
                       (a2 bit-list-listp) (b2 bit-list-listp) (c2 bit-list-listp)
                       (n natp))
  :enabled t
  :returns (moves move-list-p :hyp :guard)
  (let* ((x (bit-mat-add a1 a2))
         (s1 (summand a1 b1 c1))
         (s2 (summand a2 b2 c2)))
    (cond ((equal x (bit-mat0 n n)) nil)
          ((equal b1 b2)
           (list (list :plus 0 s1 s2)
                 (list :plus 0 (summand a2 b1 c1) (summand x b1 c1))))
          (t
           (list (list :plus 0 s1 s2)
                 (list :plus 1 (summand x b1 c1) s2)
                 (list :plus 0 (summand a2 b1 c1) (summand x (bit-mat-add b1 b2) c1))
                 (list :flip 0
                       (summand x (bit-mat-add b1 b2) c1)
                       (summand x b2 c1)))))))
\end{verbatim}

Let $s_1 = (A_1,B_1,C_1)$, $s_2 = (A_2,B_2,C_2)$ and $X = A_1 + A_2$. In the general case $B_1 \neq B_2$, the first plus replaces $s_1$ by $(X,B_1,C_1)$ and $(A_2,B_1,C_1)$. The second, at position $1$, replaces $(X,B_1,C_1)$ by $(X,B_1{+}B_2,C_1)$ and $(X,B_2,C_1)$. The third replaces $(A_2,B_1,C_1)$ by $(A_2{+}X,B_1,C_1)$, which is $s_1$ again, and by $(X,B_1,C_1)$. The final flip of $(X,B_1{+}B_2,C_1)$ with $(X,B_2,C_1)$ drops one output as zero and yields the second copy of $(X,B_1,C_1)$. When $B_1 = B_2$ two pluses suffice. When $X = 0$ the path is empty, and the lemma still holds because the two summands it claims to add are zero and \texttt{insert-all-nonzero} drops them, so the formal statement has no hypothesis on $X$.

\begin{verbatim}
(defrule add-duplicate
  (implies (and (schemep sch n)
                (obag::in (summand a1 b1 c1) sch)
                (obag::in (summand a2 b2 c2) sch))
           (let ((path (add-duplicate-path a1 b1 c1 a2 b2 c2 n))
                 (x (bit-mat-add a1 a2)))
             (and (path-validp path sch n)
                  (equal (apply-moves path sch n)
                         (insert-all-nonzero (list (summand x b1 c1) (summand x b1 c1))
                                             sch n))))))
\end{verbatim}

Combined with \texttt{correct-schemep-of-apply-moves} this gives \texttt{add-duplicate-correctness}, the form used in the rest of the development. Note that the $B$- and $C$-components of the new summand come from $s_1$ alone; the construction in the next subsection depends on this.

\subsection{Walking a Chain}

To carry the $A$-component from $A_0$ to $X$ we apply \Cref{lemma:add-duplicate-sum} once for each summand of the chain from \Cref{sec:chain}. Each application adds a pair of copies of the next partial sum, and the pair from the previous step must then be removed. A flip of a summand with itself does this, since both of its outputs have a factor added to itself and are therefore zero (\texttt{delete-pair-result}). The function \texttt{grow-chain} performs one round for each summand $u$ of the chain: the \texttt{add-duplicate-path} step with first summand $(p, B_0, C_0)$ and second summand $u$, followed by the flip that deletes the pair of $(p, B_0, C_0)$.

Concretely, suppose the scheme contains two copies of $(p,B_0,C_0)$ and the next chain element is $u=(A_u,B_u,C_u)$. \texttt{add-duplicate-path} on $(p,B_0,C_0)$ and $u$ adds two copies of $(p+A_u,B_0,C_0)$; the $B$- and $C$-components come from the first summand, as noted in \Cref{sec:adding}. The flip of $(p,B_0,C_0)$ with itself at position $0$ produces $(p,B_0,C_0{+}C_0)$ and $(p,B_0{+}B_0,C_0)$. Both are zero and are dropped, so the old pair is gone:
\[ \begin{aligned} & S \uplus \{(p,B_0,C_0),\,(p,B_0,C_0)\} \\ \to\; & S \uplus \{(p,B_0,C_0),\,(p,B_0,C_0),\,(p{+}A_u,B_0,C_0),\,(p{+}A_u,B_0,C_0)\} \\ \to\; & S \uplus \{(p{+}A_u,B_0,C_0),\,(p{+}A_u,B_0,C_0)\}. \end{aligned} \]
The invariant is that the scheme is $S$ together with one pair whose $A$-component is the current partial sum.

\begin{verbatim}
(define grow-chain ((p bit-list-listp) (b0 bit-list-listp) (c0 bit-list-listp)
                    (us mat-triple-listp) (n natp))
  :returns (moves move-list-p :hyp :guard)
  (if (atom us)
      nil
    (let ((u (car us))
          (s (summand p b0 c0)))
      (append (append (add-duplicate-path p b0 c0 (car u) (cadr u) (caddr u) n)
                      (list (list :flip 0 s s)))
              (grow-chain (bit-mat-add p (car u)) b0 c0 (cdr us) n)))))
\end{verbatim}

\texttt{chain-sum} computes the final partial sum and \texttt{partial-sums-okp} checks that every partial sum is nonzero. \texttt{grow-chain-invariant} states that, starting from a scheme containing two copies of $(p, B_0, C_0)$, with every summand of the chain in the scheme and every partial sum nonzero, the path is valid and the result is the scheme with two copies of $(\texttt{chain-sum}, B_0, C_0)$ in place of the original pair. The proof is by induction on the chain, using a separate lemma for a single round.

\subsection{Adding an Arbitrary Summand}

For the $A$ position, \texttt{add-arbitrary-a-path} finds the seed and the chain, applies \texttt{add-duplicate-path} once to the seed and the first element of the chain to obtain the first pair, and hands the rest of the chain to \texttt{grow-chain}. The hypotheses of \texttt{grow-chain-invariant} are discharged by \texttt{arb-us-okp}, the result of \Cref{sec:span}: for a correct scheme and nonzero $X$, every partial sum along \texttt{arb-us} is nonzero and \texttt{chain-sum} of it is $X$. After the $A$ leg the scheme contains two copies of $(X, B_0, C_0)$. The $B$ leg applies the same construction to this pair, using the mirror image of \texttt{add-duplicate-path} for position $1$ and a chain built from the $B$-components, and ends by deleting the pair of $(X, B_0, C_0)$; the $C$ leg does the same for position $2$. No new seed is chosen: the pair carried from the previous leg is the seed. A leg is empty when its component already has the required value. \texttt{add-arbitrary-path} is the concatenation of the three legs, and the result is \Cref{lem:add-arbitrary}, with the hypotheses of the informal lemma.

\begin{Verbatim}[fontsize=\scriptsize,samepage=true]
(defrule add-arbitrary
  (implies (and (correct-schemep sch n)
                (natp n) (<= 2 n)
                (bit-matp x n n)
                (not (equal x (bit-mat0 n n)))
                (bit-matp y n n)
                (not (equal y (bit-mat0 n n)))
                (bit-matp z n n)
                (not (equal z (bit-mat0 n n))))
           (let* ((path (add-arbitrary-path sch x y z n))
                  (s (summand x y z))
                  (sch3 (apply-moves path sch n)))
             (and (path-validp path sch n)
                  (equal sch3
                         (obag::insert s (obag::insert s sch)))
                  (correct-schemep sch3 n)))))
\end{Verbatim}

\section{Deleting Summands}
\label{sect:deleting}

\Cref{lemma:zero-subset} states that a submultiset $r$ of a correct scheme whose summands sum to zero can be removed by a valid path. A flip of a summand with itself deletes both copies of an identical pair. A zero-summing submultiset need not contain such a pair; for example, with $A \neq A'$, $(A,B,C)$, $(A',B,C)$ and $(A{+}A',B,C)$ sum to zero and are pairwise distinct. We therefore first replace every summand of $r$ by summands whose three factors are unit matrices. Among such summands a zero sum forces every summand to occur an even number of times, and they can then be removed in pairs. The path has four stages: one decomposition sweep for each of the three positions, and a pass that deletes pairs. \texttt{insert-list}, \texttt{delete-list} and \texttt{list-in-bagp} insert a list into a bag, delete one copy of each element, and test containment counting multiplicity.

\subsection{Decomposing a Summand}

Let $s$ be a summand of the scheme, $p$ a position, $M$ the factor of $s$ at $p$, and $u$ a nonzero matrix other than $M$. We add two copies of $s[p\rightarrow u]$ by \texttt{add-arbitrary-path}, then flip $s[p\rightarrow u]$ against $s$ at position \texttt{(pos-prev p)}, where the two agree. One output is $s$ with $M$ replaced by $M + u$. The other has a factor added to itself, so it is zero and is dropped. The result is the scheme with $s$ replaced by $s[p\rightarrow u]$ and $s[p\rightarrow M{+}u]$ (\texttt{replace-step}). Nothing in this step requires $u$ to be a unit matrix. That choice is made in \texttt{decompose-pos-path}, which takes a scheme, a summand $s$ of it, and a position $p$, and repeats the step with $u$ the unit matrix at the first $1$ of $M$, so that $M$ loses a $1$ each time, until $M$ is itself a unit matrix. The measure is the number of ones in $M$.

\begin{verbatim}
(define decompose-pos-path ((sch obag::bagp) (s mat-triplep) (p natp) (n natp))
  :guard (mat-triple-listp sch)
  :measure (count-ones-mat (summand-get-pos s p))
  :returns (moves move-list-p :hyp :guard)
  (b* ((xp (summand-get-pos s p))
       ((unless (and (bit-matp xp n n)
                     (natp n)
                     (<= 2 (count-ones-mat xp))))
        nil)
       (u (bit-mat-unit2 (first-one-row xp) (first-one-col-mat xp) n n))
       (sp (summand-set-pos s p u))
       (xpp (bit-mat-add xp u))
       (spp (summand-set-pos s p xpp))
       (sch2 (obag::insert spp
                           (obag::insert sp (obag::delete s sch)))))
    (append (append (add-arbitrary-path sch (car sp) (cadr sp) (caddr sp) n)
                    (list (list :flip (pos-prev p) sp s)))
            (decompose-pos-path sch2 spp p n))))
\end{verbatim}

\texttt{units-of} returns the list of unit matrices whose sum is a given matrix, one for each $1$ in it, and \texttt{set-pos-all} returns the copies of a summand with its factor at $p$ replaced by each matrix of a list in turn. \texttt{decompose-pos-invariant} states that applying the path replaces $s$ by \texttt{(set-pos-all s p (units-of M n n))} and preserves correctness. \texttt{decompose-list-pos-path} applies this to every summand of a list, and \texttt{expand-pos-list} computes the resulting list of summands without reference to moves. The latter is needed because the path for the second sweep is constructed before the first sweep is applied, so the scheme the second sweep starts from must be computed rather than observed.

\subsection{Parity and Pairs}

A unit summand is a summand whose three factors are unit matrices (\texttt{unit-summandp}). The tensor of a unit summand has a single $1$, at an index determined by the positions of the ones in its three factors, and distinct unit summands have distinct indices. Reading the tensor of a list of unit summands at the index of a summand $s$ therefore gives the number of occurrences of $s$ in the list modulo two. If the tensor is zero, that number is even.

\begin{verbatim}
(defrule even-occs-when-zero-scheme-sum
  (implies (and (obag::bagp l)
                (unit-summand-listp l n) (natp n)
                (equal (scheme-sum l n) (bit-listn0 (* n n n n n n)))
                (obag::in s l))
           (evenp (obag::occs s l))))
\end{verbatim}

In particular, the first element of a nonempty zero-summing list of unit summands occurs at least twice in any scheme that contains the list. The function \texttt{delete-pairs-path} flips the first element of the list with itself, which deletes two copies of it from the scheme, removes one further occurrence of it from the list, and continues with the rest. Applied to a zero-summing list of unit summands contained in the scheme, it removes the whole list (\texttt{delete-pairs-invariant}).

\subsection{The Lemma}

The function \texttt{zero-subset-path} performs the three sweeps at positions $0$, $1$ and $2$ and then deletes pairs.

\begin{verbatim}
(define zero-subset-path ((sch obag::bagp) (r mat-triple-listp) (n natp))
  :guard (mat-triple-listp sch)
  :returns (moves move-list-p :hyp :guard)
  (b* ((base (delete-list r sch))
       (l1 (expand-pos-list r 0 n))
       (sch1 (insert-list l1 base))
       (l2 (expand-pos-list l1 1 n))
       (sch2 (insert-list l2 base))
       (l3 (expand-pos-list l2 2 n))
       (sch3 (insert-list l3 base)))
    (append (decompose-list-pos-path sch r 0 n)
            (append (decompose-list-pos-path sch1 l1 1 n)
                    (append (decompose-list-pos-path sch2 l2 2 n)
                            (delete-pairs-path sch3 l3 n))))))
\end{verbatim}

After the three sweeps every summand of the list is a unit summand (\texttt{unit-summand-listp-of-triple-expand}), and no sweep changes the sum of the list, since the unit matrices of a matrix add up to that matrix (\texttt{scheme-sum-of-expand-pos-list}). \Cref{lemma:zero-subset} follows. The result is the scheme with $r$ removed, and it is correct.

\begin{Verbatim}[fontsize=\scriptsize,samepage=true]
(defrule zero-subset
  (implies (and (correct-schemep sch n)
                (natp n) (<= 2 n)
                (true-listp r)
                (list-in-bagp r sch)
                (equal (scheme-sum r n) (bit-listn0 (* n n n n n n))))
           (b* ((path (zero-subset-path sch r n))
                (res (apply-moves path sch n)))
             (and (path-validp path sch n)
                  (equal res (delete-list r sch))
                  (correct-schemep (delete-list r sch) n)))))
\end{Verbatim}

\section{Assembling Connectivity}
\label{sect:assembly}

The path of \Cref{thm:main} has two parts. The function \texttt{graft-path} applies \texttt{add-arbitrary-path} once for each summand of the target scheme, adding two copies of each. \texttt{graft-invariant} states that the path is valid and yields \texttt{(insert-list l (insert-list l sch))}, which remains correct, since two copies of a summand contribute nothing to the tensor over $\mathbb{F}_2$.

\begin{Verbatim}[fontsize=\scriptsize,samepage=true]
(define graft-path ((sch obag::bagp) (l mat-triple-listp) (n natp))
  :guard (mat-triple-listp sch)
  :returns (moves move-list-p :hyp :guard)
  (if (atom l)
      nil
    (append (add-arbitrary-path sch (car (car l)) (cadr (car l))
                                (caddr (car l)) n)
            (graft-path (obag::insert (car l) (obag::insert (car l) sch))
                        (cdr l) n))))
\end{Verbatim}

Starting from $S$ and adding every summand of $S'$ gives $S \uplus S' \uplus S'$. Since $S$ and $S'$ are both correct schemes, each sums to $\mathcal{M}^{(n)}$, so the submultiset $S \uplus S'$ sums to $\mathcal{M}^{(n)} + \mathcal{M}^{(n)} = 0$ over $\mathbb{F}_2$, and \texttt{zero-subset-path} removes it and one copy of $S'$ remains. The function \texttt{main-path} is the concatenation of \texttt{(graft-path sch sch2 n)} and the \texttt{zero-subset-path} that removes $S \uplus S'$ from the result.

The main theorem, stated in \Cref{sec:flipgraph}, follows by instantiating \texttt{graft-invariant} with $l$ the target scheme and \texttt{zero-subset} with the grafted scheme and $r = S \uplus S'$. No induction is needed, since each of the two theorems states the scheme its path produces.

\section{Working with a Language Model}
\label{sec:ai}

The formalization was carried out with Claude (Anthropic) through the Claude Code interface. Most of the work was done by Claude Fable 5, with Claude Opus 5 for some sessions and Claude Fable 5.1 for the final revisions. We describe the arrangement as it happened, since little has been written about using such assistants for ACL2 work.

We wrote the base of the development: bit lists, bit matrices, and the operations of \Cref{sec:bits}. We then gave the model the companion paper and asked it to propose representations for summands, schemes, moves and paths. We reviewed those definitions and fixed the conventions of \Cref{sec:bits}: \texttt{define} with \texttt{:returns}, \texttt{defrule}, structural recognizers in guards and dimensioned theorems alongside.

We then asked the model to formalize the rest of the connectivity proof using the established conventions, and within two days, it was able to state and prove the main theorem, which includes the verification of all the intermediate lemmas. Our role at that point became asking the model to explain what it had built and why, and to order changes where the explanation showed a problem. Among those changes were ensuring guard verifications for all defined functions, removing unnecessary guards and \texttt{:returns} specifications, and renaming and restructuring the books.

We also surveyed the model about what it found most helpful throughout its proof engineering sessions and it gave an interesting response.
\begin{quote}
The thing I leaned on most is that in ACL2 everything runs. Before I tried to prove anything about a construction, I ran it at n = 2 and looked at the output. That is how I found that my first mm-tensor used the wrong index convention, and that three flags in the parity book were stale, and each of those took seconds instead of the hours a failed proof attempt would have cost. It also applies to theorems. A theorem statement is a term over executable functions, so I could evaluate the conclusion of the main theorem on concrete schemes and see the path arrive before I had any proof of it. In a prover where the statement cannot be run, I would have had no way to tell a wrong construction from a hard proof.
\end{quote}
This suggests a general practice for LLM-assisted ACL2 work: evaluate new constructions and candidate theorem statements on small inputs before attempting their proofs.

We also ran the experiment in the other direction. We started a fresh session with Claude Fable 5.1, gave it Medley et al's paper~\cite{medley2027gpu} and nothing else, and asked it to formalize the paper in ACL2, with no conventions, no code and no human feedback; the model could run ACL2 and see its output. It produced a certified development of 24 books covering the whole paper, not only the connectivity theorem: the tensor and its uniqueness, the results on generalized flips, and the rank-245 scheme from the paper, decoded and checked by evaluation. Its connectivity proof is smaller than ours, and for \Cref{lem:add-arbitrary} it found a simpler construction. Where we thin the scheme's $A$-components to an independent pool so that every partial sum along the chain is nonzero (\Cref{sec:chain}), it takes the pool as the span lemma hands it over and instead builds the chain greedily, at each step picking the first element that differs from the running sum.  That choice makes the next partial sum nonzero, and one is always available because duplicate pairs are cancelled beforehand, which does not change the sum over $\mathbb{F}_2$. This greedy approach ignores the effort to ensure independence. \Cref{tab:compare} compares the two connectivity proofs, certified on the same machine with the same ACL2. Apart from our base library and reviews, both developments were written by the model. We report serial times because they measure the total proof work regardless of the number of cores.

\begin{table}[t]
\centering
\footnotesize
\begin{tabular}{lrrrrr}
\hline
 & books & lines & functions & theorems  & certification (wall, CPU) \\
\hline
guided (this paper) & 19 & 6363 & 137 & 527 & 51 s, 60 s \\
unassisted & 9 & 3005 & 108 & 409 & 1240 s, 1217 s \\
\hline
\end{tabular}
\caption{The two connectivity proofs (19 of our 29 books; 9 of the 24 unassisted books). Times are for serial certification on a MacBook Air (M5).}
\label{tab:compare}
\end{table}

We attribute the difference mainly to the fact that we disable definitions in principle and only enable them in proofs that need them, while the unassisted development does not strictly follow this convention. Its proofs then run the risk of spending a large amount of time dealing with an exponential number of cases from opening up recursive definitions. This led to six theorems and two termination proofs accounting for 90\% of the certification time of the unassisted version. In short, the unassisted run contributed ideas about the mathematics, while human guidance helped with the proof engineering.

To test whether the two developments prove the same theorem, we utilized ACL2s~\cite{DillingerMVM07,acl2s11} and its testing capabilities. A translation relates the two representations, and properties stated with \texttt{test?}~\cite{chamarthi-integrating-testing,harsh-fmcad,harsh-dissertation} over \texttt{defdata}~\cite{defdata} definitions were tested on random correct schemes for $n=2$ and $n=3$, obtained by random walks from the standard scheme, with 300 trials per property, of which 277 to 300 satisfied the hypotheses: the two notions of correct scheme agree under the translation, valid moves correspond, and the path produced by our \texttt{main-path} is valid and reaches its target under the other development's definitions, and conversely. Testing found one disagreement in representation: that the two developments encode the flip at the $B$ position with the two summands exchanged; both are consistent with \Cref{def:edges}, which only fixes the convention for position $A$. Our translation exchanges the two summands for these flips, and with that convention all tests pass.

We believe this is how ACL2 developments with AI assistance should be done moving forward. The human's role should be to enforce the proof style and convention, and provide the model with best practices, while the model writes the definitions and theorems, and focuses on the proofs. The unassisted experiment suggests that the LLMs are capable of completing difficult proof tasks on their own, what they lack is the experience on how to best utilize ACL2's features.

\section{Conclusion}\label{sec:concl}

We have presented an ACL2 formalization of the connectivity of the matrix multiplication flip graph over $\mathbb{F}_2$. The development consists of 29 books with 215 definitions and 791 theorems, all certified by \texttt{cert.pl} with a development snapshot of ACL2 8.7 on SBCL 2.6.4, with no trust tags, \texttt{skip-proofs} or \texttt{defaxiom}. We also provide a discussion of working with a large language model on ACL2 development.

No connectivity proof for flip and plus edges is known over fields other than $\mathbb{F}_2$, so a formalization over $\mathbb{Q}$ would first need one. It would also be interesting to give a model only the definitions and the statement of the main theorem, without the companion paper, to see whether it finds the intermediate lemmas itself.

\section*{Acknowledgments}
This work was partially supported by the Defense Advanced Research Projects Agency under award number HR0011259E006. Approved for public release: distribution is unlimited. The views, opinions and/or findings expressed are those of the authors and should not be interpreted as representing the official views or policies of the Department of Defense or the U.S. Government.

\bibliographystyle{eptcs}
\bibliography{references}

\end{document}